\documentclass[conference]{IEEEtran}
\pdfoutput=1

\usepackage{cite}
\usepackage{amssymb}
\usepackage{amsmath}
\usepackage{graphicx}
\usepackage{booktabs}
\usepackage{multirow}
\usepackage{pifont}

\begin{document}

\title{Optimizing Quantum Measurement Shots}

\author{\IEEEauthorblockN{Tong Li$^{1*}$, Yipei Liu$^{1*}$, Jinyang Li$^{2}$, and Lei Yang$^{1\dagger}$}
\IEEEauthorblockA{$^{1}$George Mason University, Fairfax, VA, USA\\
$^{2}$Miami University, Oxford, OH, USA\\
\{tli24, yliu71, lyang29\}@gmu.edu, lij270@miamioh.edu\\
$^{*}$Equal contribution\qquad $^{\dagger}$Corresponding author}}

\maketitle

\begin{abstract}
In today's quantum-as-a-service cloud offerings, users are charged by the
number of measurement shots, and the shot count also directly determines
output fidelity. Existing tools either stop execution online or derive a
budget from a closed-form noise model; neither predicts the fidelity a
given circuit will actually reach. We propose an
automated optimization framework for quantum measurement shots: given a
query circuit and a target backend, it determines a shot budget that
balances fidelity and cost. Its main path retrieves behaviorally similar
records from an offline shot--fidelity database, fits a parametric
convergence model, and derives a confidence-bounded recommendation.
On 327 test circuits spanning four circuit families and six noise
snapshots, the framework raises the fidelity attainment rate of the 271
circuits served by its main path from 80.4\% to 93.0\% under the same
total budget and, over all circuits, meets the fidelity target with 23\%
fewer shots (790 on average) than a uniform baseline.
Validation on a real IBM~Quantum device confirms that the recommendations
transfer to hardware: the measured fidelity matches the simulation within
0.0033, and the recommended budget is near-optimal, with further shots
yielding only marginal reliability gains.
\end{abstract}


\section{Introduction}

Quantum computing promises advantages in combinatorial
optimization~\cite{farhi2014qaoa}, quantum
chemistry~\cite{peruzzo2014vqe}, and machine
learning~\cite{biamonte2017qml}, yet its practical value depends first on
whether the computed result can be trusted. On today's noisy
intermediate-scale quantum (NISQ) hardware~\cite{preskill2018nisq}, gate
errors, decoherence, crosstalk, and readout imperfections accumulate
throughout execution~\cite{cai2023qem} and drive the observed output away
from the intended evolution. Fidelity~\cite{nielsen2010quantum}, which
captures how close the actual output is to the ideal one, is therefore the
standard criterion for deciding whether a quantum computation remains
meaningful in practice.

Fidelity is shaped not only by hardware noise but also by how outputs are
obtained. Quantum information can only be accessed through repeated
measurement, so the result of a circuit must be statistically
reconstructed from a finite number of measurement
shots~\cite{wecker2015progress}. More shots bring the sampled distribution
closer to the underlying state, but every shot requires another round of
qubit preparation, execution, and readout, which costs runtime and, on
cloud platforms, money. Shot selection is thus a trade-off between
reliability and cost: too few shots yield unstable, low-fidelity results,
while too many incur unnecessary expense.

In existing studies and experimental workflows~\cite{kandala2017vqe,
harrigan2021qaoa, arute2019supremacy}, the shot count is still set ad hoc
by users, who rarely know how hardware noise and circuit characteristics
affect the required budget. The outcome is either unreliable output or
wasted cost. Online stopping rules~\cite{10.1145/3841468} halt execution
once the sampled distribution stops changing, but need an interactive loop
and reveal nothing about the fidelity reached; closed-form noise
models~\cite{10.1145/3816440.3818544} give a budget before execution, but
target a majority-vote success probability and see the circuit only as
depth and width. What is missing is a framework that predicts,
\emph{before} execution and from the circuit's own behavior, both the
shot budget and the output fidelity it will reach.

This paper treats shots as an allocatable resource whose proper budget
varies across circuits and noise conditions~\cite{arrasmith2020effect,
kubler2020adaptive}, and develops an automated framework that recommends a
circuit- and backend-specific shot budget toward a user-specified fidelity
target. The main contributions are as follows.
\begin{itemize}
\item We show on real hardware that shot requirements vary substantially
across circuits and backends, so ad hoc or uniform shot settings are
suboptimal in both reliability and measurement cost.
\item We propose an automated shot recommendation framework that combines
density-based clustering, progressive-fidelity matching, and
confidence-bounded curve fitting, with a graph neural network (GNN)
fallback for out-of-distribution circuits.
\item We build a benchmark database of 3{,}274 shot--fidelity records
spanning four circuit families and six IBM~Quantum noise snapshots,
providing structured and reusable support for reliability-aware shot
recommendation.
\item We evaluate the framework on 327 test circuits under six IBM~Quantum
noise snapshots and on a real IBM~Quantum device, showing a 93.0\% versus 80.4\%
attainment rate at equal budget on the 271 circuits served by the main
path, 23\% shot savings at the target fidelity, and near-optimal budgets
on live hardware.
\end{itemize}

\section{Related Work}\label{sec:related}

\textbf{Shot allocation in iterative quantum algorithms.}
Several works reduce measurement cost in variational algorithms by adapting
the shot count across optimization iterations, based on gradient
statistics~\cite{kubler2020adaptive}, output-distribution
adaptation~\cite{vwhk-22b8}, training acceleration for quantum machine
learning~\cite{10109117}, or reinforcement
learning~\cite{liang_artificial-intelligence-driven_2024}. They allocate
shots \emph{across the iterations} of a training loop and are complementary
to a pre-execution recommendation for a fixed circuit.

\textbf{Shot-count estimation for a fixed circuit.}
Seksaria and Prabhakar~\cite{seksaria2025shots} estimate the shots a noisy
circuit needs to reach a target \emph{variance} of an expectation-value
estimator, decomposing the variance into a statistical term and a bias
floor; our uncertainty model builds on the same
$\mathcal{O}(1/\sqrt{s})$ scaling. Two recent works ask how many shots a
fixed circuit needs. Kulkarni and Mandal~\cite{10.1145/3816440.3818544}
derive a closed-form count from device calibration data (coherence times,
gate and readout error rates) and circuit depth, targeting the success
probability of a majority vote over the shots; it is inexpensive but
presumes that every shot can be labeled correct or incorrect and sees the
circuit only through its depth and width. Bisicchia et
al.~\cite{10.1145/3841468} answer \emph{online}: shots are executed in
batches and stopped once successive empirical distributions stop changing,
a black-box rule that needs an interactive execution loop, cannot tell how
far the stabilized distribution is from the ideal output, and has been
evaluated only on noisy simulators. We instead recommend a budget
\emph{before} execution, from a few pilot samples and an offline database
of circuits with similar behavior under similar noise, together with the
predicted fidelity against the ideal distribution and a confidence bound,
and validate it on a real device.

\textbf{Learning-based fidelity prediction.}
Data-driven reliability models~\cite{9877896} and fidelity
estimators for robust circuit design~\cite{wang2022quest} predict the
fidelity of a circuit under a fixed execution configuration. We instead
predict the entire shot--fidelity convergence curve and invert it to obtain
a shot budget, using a reference-free behavioral signal measured from
samples rather than static features alone. To our knowledge, this is the
first data-driven framework that recommends a pre-execution shot budget
toward a target output fidelity, with a predicted fidelity and a confidence
bound, from the observed shot--fidelity behavior of similar circuits under
similar noise.

\section{Preliminaries}

\textbf{Measurement shots and fidelity.}
Each execution of a circuit yields one bitstring, so the output
distribution is estimated from $s$ repeated executions, the
\emph{measurement shots}. The estimate $\hat{p}_s$ deviates from the true
distribution $p$ at the standard $\mathcal{O}(1/\sqrt{s})$
rate~\cite{seksaria2025shots}, so fidelity improves rapidly at low shot
counts and then saturates~\cite{wang2021noiseinduced}. We quantify output
quality by the Hellinger fidelity~\cite{jozsa1994fidelity,
le2012asymptotic} between two distributions $p$ and $q$,
\begin{equation}
  F_H(p,q) = \Bigl(\sum_x \sqrt{p_x \, q_x}\Bigr)^2,
\end{equation}
where $x$ ranges over the $2^{n_q}$ bitstrings of an $n_q$-qubit circuit;
$0 \le F_H \le 1$, with $F_H=1$ for identical distributions and $F_H=0$
for disjoint supports. The fidelity at shot level $s$ is
\begin{equation}
  F(s) = F_H(\hat{p}_s,\; p_{\mathrm{ideal}}),
\end{equation}
the similarity between the noisy sampled distribution and the ideal
noiseless distribution. As $s$ grows, sampling noise shrinks and $F(s)$
increases monotonically toward an asymptote set by the intrinsic hardware
noise.

\textbf{Parametric convergence model.}
Our target is not a single fidelity value but the fidelity curve as a
function of the shot budget. Because the curve saturates, we model it as
\begin{equation}
\label{equ:regression}
\hat{F}(s) = F_\infty - \frac{a}{s^b},
\end{equation}
where $F_\infty$ is the asymptotic fidelity, $a>0$ controls the
convergence speed, and $b$ is the decay exponent, consistent with the
diminishing-return behavior of fidelity-versus-shots
curves~\cite{seksaria2025shots, flammia2011direct}. The model is fitted
locally from historical records that resemble the query circuit rather
than as one universal model, so the predicted curve adapts to the
query-specific context.

\section{Observation and Motivation}

\begin{figure}[t]
	\begin{center}
		\includegraphics[width= \columnwidth]{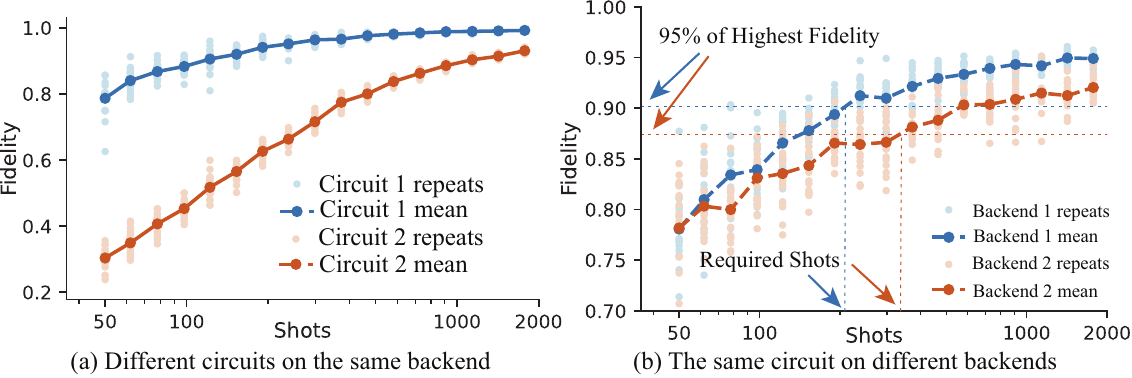}
		\caption{Observation on real quantum hardware.}
		\label{fig:real_observation}
	\end{center}
\end{figure}

Fig.~\ref{fig:real_observation} reports measurements on real IBM~Quantum
hardware. In Fig.~\ref{fig:real_observation}(a), a 5-qubit random
parameterized circuit of depth~2 (Circuit~1) and a 7-qubit HEA brickwall
circuit of depth~3 (Circuit~2) are executed on the same backend with
increasing shot counts, recording the mean fidelity and the spread over
repeated runs. Three observations follow.

\textbf{Observation 1: a shot--fidelity trade-off exists, but users cannot
see it before running their circuits.}
Fidelity increases with shots for both circuits. Circuit~2 rises from
about 0.3 to 0.9 as the budget grows from 50 to 1{,}600 shots; since a
fidelity around 0.3 is rarely meaningful, shots are a critical resource
rather than a minor tuning parameter. Circuit~1, in contrast, exceeds 0.9
at only 200 shots, beyond which extra shots add cost but little fidelity.
Because the curve of a given circuit is unknown in advance, users can
neither tell how many shots suffice nor balance quality against cost by
hand.

\textbf{Observation 2: different circuits require different shots.}
Although both circuits run on the same backend, Circuit~1 reaches the
high-fidelity region and starts to converge much earlier than Circuit~2.
Shot demand is strongly circuit-dependent, so a one-size-fits-all budget
over-serves easy circuits and under-serves hard ones; allocation must be
circuit-aware.

\textbf{Observation 3: different backends require different shots for the
same circuit.}
Fig.~\ref{fig:real_observation}(b) shows Circuit~1 on two IBM~Quantum
backends (\texttt{ibm\_marrakesh} and \texttt{ibm\_pittsburgh}), measured
at a different time from (a), so absolute levels are not comparable across
panels. Taking
95\% of each backend's achievable maximum fidelity as the acceptance
criterion (0.901 for Backend~1 and 0.874 for Backend~2), Backend~1 meets
it with about 200 shots whereas Backend~2 needs about 350. Shot demand is
therefore backend-dependent as well.

These observations motivate an automated, circuit- and backend-aware shot
recommendation framework.

\begin{figure*}[t]
	\begin{center}
		\includegraphics[width= 1.7\columnwidth]{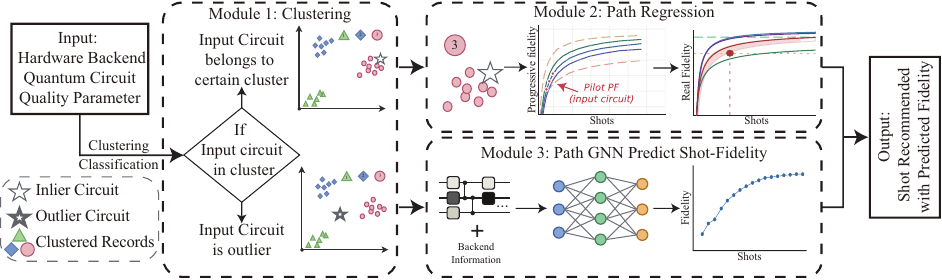}
		\caption{Overview of the proposed shot recommendation framework.
Inputs are backend information, a quantum circuit, and a user-specified
quality parameter $\boldsymbol{\alpha}$. Module~1 (Clustering) assigns the
query to an existing cluster or flags it as an outlier. In-distribution
circuits follow Module~2 (Regression), where pilot progressive-fidelity
simulation and curve matching produce a confidence-bounded shot
recommendation; outliers are handled by Module~3 (GNN), which predicts
fidelity behavior directly from circuit graph structure and backend
features.}
		\label{fig:overview}
	\end{center}
\end{figure*}

\section{Optimization Framework}

\subsection{Problem Definition}\label{sec:problem_def}

Given a quantum circuit~$C$, a target hardware backend with noise
configuration~$\mathcal{N}$, and a user-specified quality
parameter~$\alpha \in (0,1)$, the problem of optimizing quantum
measurement shots is to determine the minimum number of shots~$s^*$ such
that the resulting Hellinger fidelity satisfies
$F(s^*) \geq \alpha \cdot F_{\mathrm{conv}}$ with high confidence.
Here $\alpha$ controls the acceptable fidelity loss relative to the
converged fidelity~$F_{\mathrm{conv}}$ and lets users trade measurement
cost against output reliability according to their application.

\subsection{Workflow Overview}

The framework recommends shots through a runtime workflow whose supporting
modules are built offline. The offline component is a dataset that records
the shot--fidelity behavior of diverse circuits on different backends under
noise models collected at different times: for each circuit--backend
setting, the circuit is executed over a sequence of shot budgets and the
fidelity at each level is stored. This dataset supports the clustering and
regression modules of the primary path and provides supervised training
data for the GNN fallback.

At runtime (Fig.~\ref{fig:overview}), Module~1 classifies the input
circuit against the clustered database and routes it downstream. A circuit
matched to an existing cluster is forwarded to Module~2, the regression
path, which estimates its shot--fidelity curve from the recorded behavior
of similar circuits. A circuit that cannot be assigned to any cluster is handled
by Module~3, a GNN predictor that represents it as a graph and predicts
its shot--fidelity behavior from circuit structure and backend information
with a model trained on the full database. In both cases, the predicted behavior
determines the recommended shot budget, and the framework returns the
recommended shots together with the predicted fidelity curve, so that
users know the expected output quality before execution.

\subsection{Module 1: Clustering}\label{sec:clustering}

Let $\mathbf{x}_i \in \mathbb{R}^d$ ($d{=}9$, Section~\ref{sec:exp_setup})
denote the feature vector of the $i$-th historical record. After z-score standardization, the records are
partitioned with HDBSCAN~\cite{mcinnes2017hdbscan}, a density-based
algorithm that discovers clusters of varying density and shape without a
predefined cluster count. When a query arrives, HDBSCAN's approximate
prediction assigns it to the nearest cluster if it falls in a sufficiently
dense region; otherwise it is labeled an outlier ($-1$) and routed to
Module~3, so every query receives a recommendation. Within each cluster,
records are further organized into coarse shots-complexity tiers by
percentile boundaries of their converged shots values; the tier labels are
used by Module~2 to estimate the convergence difficulty of a query.

\subsection{Module 2: Regression}

\begin{figure}[t]
	\begin{center}
		\includegraphics[width= \columnwidth]{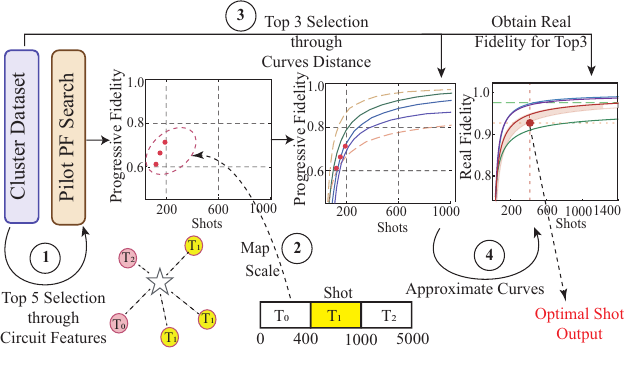}
		\caption{Workflow of Module~2 (Regression).
\ding{172}~Retrieve $\boldsymbol{K_s}$ structural neighbors and vote on a
shots-complexity tier.
\ding{173}~Measure pilot progressive fidelity at tier-derived shots levels.
\ding{174}~Match the query's PF curve against cluster records to select
$\boldsymbol{K_{\mathrm{pf}}}$ neighbors.
\ding{175}~Fit a parametric model with confidence bounds to the matched
neighbors' real-fidelity curves to produce the recommended shots.}
		\label{fig:path2}
	\end{center}
\end{figure}

Given a query and its cluster, the regression path proceeds in four stages
(Fig.~\ref{fig:path2}).

\subsubsection{Structural Neighbor Retrieval}
(Stage~\ding{172}.)
Within the assigned cluster, the $K_s$ records closest to the query in
normalized feature space (Euclidean distance) are retrieved as
\emph{structural neighbors}~\cite{cover1967knn}; they share similar depth,
gate composition, and noise conditions. A majority vote over their
pre-assigned shots-complexity tiers estimates the query's expected
convergence regime.

\subsubsection{Pilot Progressive-Fidelity Simulation}
(Stage~\ding{173}.)
The voted tier is mapped to a range of the geometric shots sequence, and
$P$ representative levels
$\mathcal{S}_{\mathrm{pilot}} = \{s_1, \ldots, s_P\}$ are selected from
its lower portion, where convergence behavior is most informative. The
query is simulated only at these levels, measuring the
\textbf{progressive fidelity}~(PF) between consecutive shots levels:
\begin{equation}
  \mathrm{PF}(s_k)
  = \frac{1}{R}\sum_{r=1}^{R}
    F_H\!\bigl(\hat{p}^{(r)}_k,\;\hat{p}^{(r)}_{k+1}\bigr),
\end{equation}
where $\hat{p}^{(r)}_k$ is the noisy output distribution at level $s_k$ in
the $r$-th of $R$ repetitions. Unlike the real fidelity, PF requires no
ideal statevector distribution and is computable from experimental samples
alone; $\mathrm{PF}(s_k) \to 1$ indicates that the sampled distribution
has stabilized and further shots yield diminishing returns, and a similar
consecutive-distribution distance was concurrently used as an online
stopping rule~\cite{10.1145/3841468}. Here, instead, the pilot PF
values serve as a compact behavioral fingerprint of the query's convergence
under noise that is matched against the database, and they are the
\emph{only} simulation cost incurred for the query:
$P \times R_{\mathrm{pilot}}$ simulator invocations, an order of magnitude
fewer than a full fidelity sweep.

\subsubsection{PF Curve Matching}
(Stage~\ding{174}.)
The query's pilot PF curve is compared with the stored PF curves of all
records in the cluster through the root-mean-square distance over the
shared pilot levels,
\begin{equation}
  d_{\mathrm{PF}}(q, n)
  = \sqrt{\frac{1}{|\mathcal{S}_{\mathrm{pilot}}|}
    \sum_{s \in \mathcal{S}_{\mathrm{pilot}}}
    \bigl(\mathrm{PF}_q(s) - \mathrm{PF}_n(s)\bigr)^{\!2}},
\end{equation}
and the $K_{\mathrm{pf}}$ records with the smallest distance become the
\emph{matched neighbors}. This two-stage matching is a key design choice: feature-space proximity alone cannot capture circuit-level
differences arising from specific gate angles or qubit mappings, whereas
the PF signature directly measures the query's actual convergence
behavior under noise.

\subsubsection{Parametric Approximation and Recommendation}
(Stage~\ding{175}.)
The matched neighbors' \emph{real-fidelity} curves are retrieved from the
database and used to fit the convergence model of
Eq.~\eqref{equ:regression}, with each neighbor weighted by
$w_n = 1/(1 + d_{\mathrm{PF},n})$ so that behaviorally closer neighbors
contribute more. Predictive uncertainty follows the finite-shot scaling
\begin{equation}
  \sigma(s) = \frac{c}{\sqrt{s}},
\end{equation}
where $c$ is estimated from the empirical standard deviations of the
matched references. With the target
$F_{\mathrm{target}} = \alpha \cdot \hat{F}_{\mathrm{conv}}$, where
$\hat{F}_{\mathrm{conv}}$ is the weighted average of the neighbors'
converged fidelities, the recommended shots are
\begin{equation}
\label{equ:recommendation}
  s^* = \arg\min_{s} \;\; s
  \quad \text{s.t.} \quad
  \hat{F}(s) - z_\gamma \cdot \frac{c}{\sqrt{s}} \;\geq\; F_{\mathrm{target}},
\end{equation}
where $z_\gamma$ is the standard-normal quantile for the desired one-sided
confidence level~$\gamma$. The recommendation is thus accurate in
expectation and robust to finite-shot statistical fluctuations.

\subsection{Module 3: GNN Fallback}

\begin{figure}[t]
	\begin{center}
		\includegraphics[width= 0.8\columnwidth]{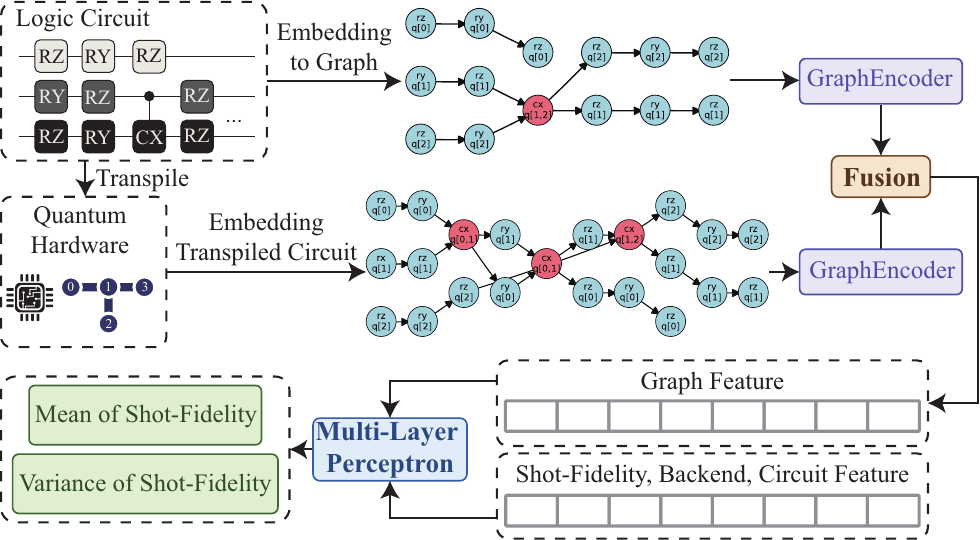}
		\caption{Architecture of Module~3 (GNN). The logical circuit and
its hardware-transpiled counterpart are embedded by separate graph
encoders; the fused representation is combined with shot-fidelity,
backend, and circuit features and fed to an MLP that predicts the mean and
variance of shot-fidelity behavior.}
		\label{fig:GNN}
	\end{center}
\end{figure}

For circuits that Module~1 cannot assign to any cluster, retrieved
neighbors are not representative and neighborhood-based regression becomes
unreliable. Module~3 instead learns the relationship among circuit
structure, backend condition, shot budget, and fidelity with a graph
neural network~\cite{kipf2017semi}, following data-driven reliability
modeling of quantum circuits~\cite{9877896, wang2022quest}. The logical
circuit and its hardware-transpiled counterpart are each represented as a
directed acyclic graph (nodes are gates, edges are dependencies along
qubit wires), so that both the algorithmic structure and the
hardware-aware changes from basis conversion, routing, and coupling
constraints are captured. As shown in Fig.~\ref{fig:GNN}, two graph
encoders embed the two views; the fused embedding is concatenated with
backend, circuit, and shot-fidelity features and fed to an MLP that
predicts the mean and variance of fidelity at each shot level. The model
is trained on the full offline dataset, and
the final recommendation applies the same confidence-bounded rule of
Eq.~\eqref{equ:recommendation}, keeping Module~3 fully compatible with the
framework.

\section{Experimental Evaluation}\label{sec:experiment}

\subsection{Experimental Setup}\label{sec:exp_setup}

\textbf{Circuit families and dataset.}
The circuit library comprises four families with
$n_q \in \{5, 6, 7, 8\}$ qubits, ordered by increasing structural
randomness. \emph{VQE}: hardware-efficient ansatz (HEA) brickwall circuits
with alternating parameterized rotations ($R_Y$--$R_Z$ or
$R_X$--$R_Y$--$R_Z$) and CNOT entanglers, with layer count
$L \in \{1,2,3,4\}$ and angle scale $\eta \in \{0.5, 1.0, \pi\}$ sampled
per circuit. \emph{QAOA}: circuits with the QAOA gate topology of
alternating $ZZ$-interaction and $R_X$ mixer layers on a linear-chain
coupling map. Both families use randomly sampled rather than variationally
optimized parameters, preserving their structural characteristics while
enabling diverse instance generation. \emph{RandPQC}: semi-structured parameterized
circuits with activation probability
$p_{\mathrm{active}} \in \{0.5, 0.75, 1.0\}$ and depth factor
$d_f \in \{0.5, 1.0, 1.5, 2.0\}$. \emph{Random}: maximally unstructured
circuits from Qiskit's \texttt{random\_circuit}~\cite{qiskit2019} with
depth in $\{3, 5, 8, 10, 15\}$, serving as stress tests.

Noise models are built from six historical calibration snapshots of two
IBM~Quantum backends (\texttt{ibm\_marrakesh} and
\texttt{ibm\_pittsburgh}), three dates each, and encode depolarizing gate
errors calibrated per gate type, readout errors as bit-flip confusion
matrices, and thermal relaxation parameterized by per-qubit $T_1$ and
$T_2$. Several dated snapshots rather than a single \texttt{FakeBackend}
let the database capture the temporal drift of real hardware, so the
recommender generalizes across noise conditions. Simulating the circuit library under
these snapshots yields 3{,}274 shot--fidelity records. Each curve is collected on a
geometric shots sequence, $\mathcal{S} \subset [100,\, 15{,}000]$ with
ratio $r{=}1.5$ for QAOA-type circuits and
$\mathcal{S} \subset [50,\, 5{,}000]$ with $r{=}1.25$ otherwise, with
$R{=}30$ repetitions per level. The feature vector has six circuit-level
features (depth, total and two-qubit gate counts, SWAP count, coupling
edges, edge multiplicity) and three noise-level features (mean two-qubit
gate error, readout error, $T_2$). The regression-path hyperparameters,
set empirically on the training partition, are $K_s{=}5$, $P{=}4$ pilot
levels with $R_{\mathrm{pilot}}{=}10$ repetitions each,
$K_{\mathrm{pf}}{=}3$, and $z_\gamma{=}1.645$ (one-sided 95\% confidence);
a query therefore costs only $P \times R_{\mathrm{pilot}} = 40$ pilot
simulator runs.

\textbf{Evaluation protocol.}
The database is split 90\%/10\% (seed~42) into 2{,}947 training and 327
test records. Among the test set, 271~circuits are HDBSCAN inliers handled
by the regression path (VQE~111, QAOA~72, RandPQC~65, Random~23) and
56~outliers fall back to the GNN predictor (QAOA~2, RandPQC~11,
Random~43). The actual fidelity of a test circuit at a given shot count is
the mean Hellinger fidelity over 30 independent simulator seeds against
the noiseless statevector distribution. Uniform allocation is the baseline: at the same total budget as our
method in Section~\ref{sec:exp_attain}, and at seven fixed levels from 128
to 8{,}192 shots per circuit in Section~\ref{sec:exp_fid}. Unless stated otherwise, $\alpha{=}0.95$, i.e., at most 5\%
fidelity loss relative to $F_{\mathrm{conv}}$, for which the fidelity at
8{,}192 shots (Baseline~7) serves as a proxy.

\subsection{Experiment~1: Fidelity Attainment Rate}
\label{sec:exp_attain}

\begin{figure}[t]
	\begin{center}
		\includegraphics[width= \columnwidth]{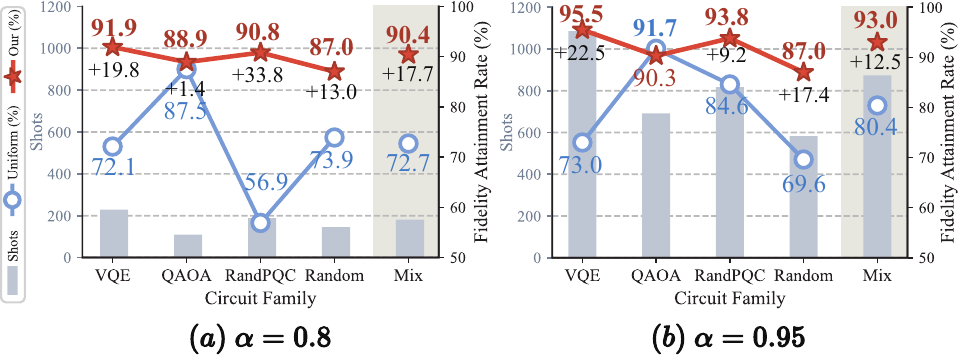}
		\caption{Per-family attainment rates and average shot budgets of the 271
regression-path circuits at (a)~$\boldsymbol{\alpha=0.8}$ and
(b)~$\boldsymbol{\alpha=0.95}$. Bars show
average shots; lines show attainment rates of our method and of uniform
allocation.}
		\label{fig:attainment_family}
	\end{center}
\end{figure}

\begin{figure}[t]
	\begin{center}
		\includegraphics[width= \columnwidth]{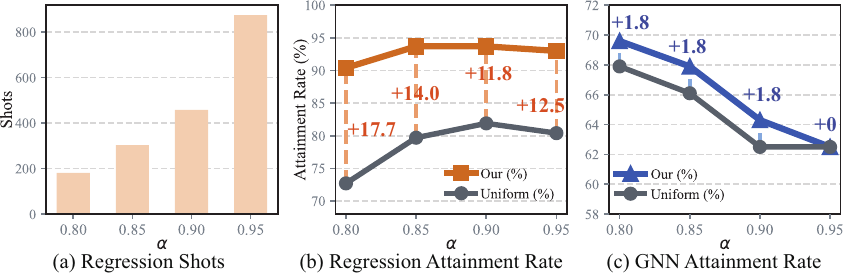}
		\caption{Performance across $\alpha$ thresholds.
(a)~Average recommended shots and (b)~attainment rate (adaptive vs.\
uniform) on the 271 regression-path circuits; (c)~attainment rate on the
56 GNN-fallback circuits.}
		\label{fig:attainment_alpha}
	\end{center}
\end{figure}

The problem of Section~\ref{sec:problem_def} is posed per circuit, so we
first evaluate the \textbf{fidelity attainment rate}, the percentage of test circuits whose actual fidelity reaches
$\alpha \cdot F_{\mathrm{conv}}$, a circuit-level measure of
recommendation reliability. This experiment covers the 271 circuits served
by the regression path, the main path of the framework; the 56 outliers
(Fig.~\ref{fig:attainment_alpha}(c)) are examined in
Section~\ref{sec:exp_fid}. For a fair comparison, the uniform
baseline of each family receives the same total budget as the adaptive
method within that family, distributed equally over its circuits, which
isolates the effect of adaptive versus equal allocation.

Fig.~\ref{fig:attainment_family} shows the per-family attainment rates of
the 271 regression-path circuits at $\alpha{=}0.8$ and $\alpha{=}0.95$. At $\alpha{=}0.8$, where a larger
fidelity loss is tolerated and budgets are much lower, adaptive allocation
already attains 90.4\% overall versus 72.7\% for uniform allocation, a gain
of 17.7~percentage points at the same budget. RandPQC shows the largest gap
($+$33.8\%), indicating that a uniform budget is often insufficient while
the recommender shifts shots to the harder instances; VQE and Random gain
$+$19.8\% and $+$13.0\%, whereas QAOA differs only marginally (88.9\% vs.\
87.5\%) because most QAOA circuits already reach the target with modest
shot counts. At $\alpha{=}0.95$, the recommender brings 93.0\% of these circuits
above their target (shaded region in Fig.~\ref{fig:attainment_family})
compared with 80.4\% under uniform allocation
($+$12.5 points), most pronounced for VQE ($+$22.5\%), where it correctly
allocates higher budgets, followed by Random ($+$17.4\%) and RandPQC
($+$9.2\%); QAOA is again nearly identical. The recommender is thus
effective under both relaxed and strict requirements, and the benefit is
highly circuit-dependent.

Fig.~\ref{fig:attainment_alpha} extends the analysis across four $\alpha$
thresholds. The average recommended shots rise steadily from 181 at
$\alpha{=}0.80$ to 874 at $\alpha{=}0.95$, a nearly 5$\times$ difference
that lets users control their measurement budget directly through
$\alpha$ (Fig.~\ref{fig:attainment_alpha}(a)). Across all thresholds the
adaptive recommender attains 90--94\% of the regression-path circuits,
outperforming uniform allocation (73--81\%) by 12--18~percentage points
(Fig.~\ref{fig:attainment_alpha}(b)).

\subsection{Experiment~2: Mean Fidelity Comparison}
\label{sec:exp_fid}

\begin{table}[t]
\centering
\caption{Mean Hellinger fidelity under fixed uniform baselines and our
adaptive recommender ($\boldsymbol{\alpha=0.95}$) on all 327 test circuits
(271 regression path $+$ 56 GNN fallback). The last four rows break down
Ours and its target $\boldsymbol{\alpha \cdot F_{\mathrm{conv}}}$ by
path: Reg.\ covers the 271 regression-path circuits (VQE~111, QAOA~72,
RandPQC~65, Random~23) and GNN the 56 fallback circuits (QAOA~2,
RandPQC~11, Random~43).}
\label{tab:combined_comparison}
\setlength{\tabcolsep}{2.5pt}
\begin{tabular}{l c c c c c c}
\toprule
\multirow{2}{*}{\textbf{Method}} & \multirow{2}{*}{$\boldsymbol{\overline{shots}}$} & \textbf{VQE} & \textbf{QAOA} & \textbf{RandPQC} & \textbf{Random} & \textbf{Mix} \\
& & (\#111) & (\#74) & (\#76) & (\#66) & (\#327) \\
\midrule
Baseline 1 &   128 & 0.7014 & 0.8019 & 0.7204 & 0.6185 & 0.7118 \\
Baseline 2 &   256 & 0.7936 & 0.8385 & 0.8097 & 0.6698 & 0.7825 \\
Baseline 3 &   512 & 0.8561 & 0.8602 & 0.8643 & 0.6959 & 0.8266 \\
\midrule
$\alpha \cdot F_{\mathrm{conv}}$ & --- & \textsl{0.8759} & \textsl{0.8414} & \textsl{0.8701} & \textsl{0.6831} & \textsl{0.8278} \\
\textbf{Ours} & \textbf{790} & \textbf{0.8904} & \textbf{0.8539} & \textbf{0.8754} & \textbf{0.6848} & \textbf{0.8372} \\
\midrule
Baseline 4 &  1024 & 0.8917 & 0.8728 & 0.8924 & 0.7087 & 0.8507 \\
Baseline 5 &  2048 & 0.9095 & 0.8854 & 0.9083 & 0.7150 & 0.8645 \\
Baseline 6 &  4096 & 0.9180 & 0.8891 & 0.9150 & 0.7177 & 0.8703 \\
Baseline 7 &  8192 & 0.9220 & 0.8857 & 0.9159 & 0.7190 & 0.8714 \\
\midrule
$\alpha \cdot F_{\mathrm{conv}}$ (Reg.) & --- & \textsl{0.8759} & \textsl{0.8463} & \textsl{0.8723} & \textsl{0.7362} & \textsl{0.8553} \\
Ours (Reg.) & 874 & 0.8904 & 0.8603 & 0.8841 & 0.7544 & 0.8694 \\
$\alpha \cdot F_{\mathrm{conv}}$ (GNN) & --- & --- & \textsl{0.6646} & \textsl{0.8570} & \textsl{0.6547} & \textsl{0.6948} \\
Ours (GNN) & 384 & --- & 0.6248 & 0.8241 & 0.6475 & 0.6814 \\
\bottomrule
\end{tabular}
\end{table}

We next compare the mean fidelity obtained at the recommended budgets with
fixed-shot baselines.
Table~\ref{tab:combined_comparison} reports the results on all 327 test
circuits. The recommender reaches a mean fidelity of 0.8372 with an
average of only 790~shots, exceeding the aggregate target of 0.8278,
whereas Baseline~4 needs 1{,}024 shots to reach 0.8507: our method uses
23\% fewer shots while still meeting the user-specified quality
requirement. On the 271 regression-path circuits alone (Reg.\ rows), the recommender
attains 0.8694 with 874~shots on average, above the target of 0.8553
(all 111 VQE test circuits are inliers, so the VQE entries of the Ours and
Ours~(Reg.) rows coincide); this
is about 15\% fewer shots than the 1{,}024-shot baseline (0.8780) and
substantially higher fidelity than 512~shots (0.8523), showing that the
additional budget is allocated where it matters. The per-family budgets
reveal the mechanism: VQE circuits receive 1{,}086~shots on average
because their deep ansatz structure needs more measurements to stabilize
under noise, whereas QAOA circuits receive only 692 owing to their faster,
structured convergence. A fixed-shot allocation cannot perform this
cross-family redistribution and is therefore inherently resource-wasteful.
For the 56 GNN-fallback
outliers (GNN rows), the
predictor reaches 0.6814 with 384~shots, 1.93\% below their target of
0.6948; the gap is modest for circuits without similar references and is
expected to narrow as the database grows and such circuits migrate to the
regression path. In terms of attainment
(Fig.~\ref{fig:attainment_alpha}(c)), the
recommender matches uniform allocation on these circuits ($+$1.8\% at $\alpha \le 0.90$,
identical at $\alpha{=}0.95$). This weaker advantage is expected for
clustering outliers, whose fidelity curves are inherently harder to
predict; the value of the fallback lies in \emph{coverage}, extending
recommendations to all 327 circuits, rather than per-circuit optimality.

\subsection{Experiment~3: Real-Hardware Validation}
\label{sec:exp_hw}

\begin{figure}[t]
	\begin{center}
		\includegraphics[width= \columnwidth]{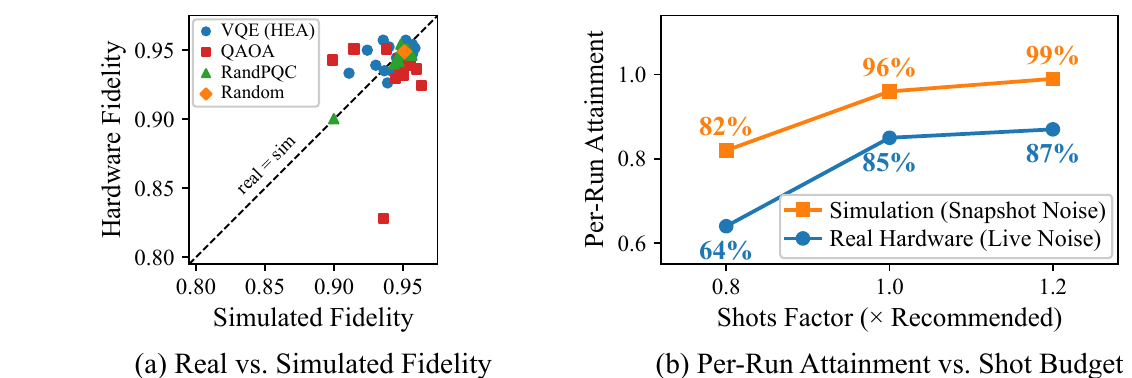}
		\caption{Real-hardware validation on \texttt{ibm\_marrakesh}
(40 circuits $\times$ 30 repetitions). (a)~Measured hardware fidelity
versus simulated fidelity at the recommended shots. (b)~Per-run attainment
at $\boldsymbol{0.8N}$, $\boldsymbol{1.0N}$, and $\boldsymbol{1.2N}$ under
the stored snapshot noise (simulation) and on the real device (live
noise), where $\boldsymbol{N}$ is the recommended shots.}
		\label{fig:real_hw}
	\end{center}
\end{figure}

Live-device noise inevitably drifts away from any stored snapshot. We
therefore validate on the
IBM~Quantum device \texttt{ibm\_marrakesh} with 40 test circuits from all
four families (Fig.~\ref{fig:real_hw}(a)). The
framework recommends a budget $N = s^*$ for each circuit exactly as in
simulation ($\alpha{=}0.95$), and each circuit is executed on the device at
$0.8N$, $1.0N$, and $1.2N$ with 30 independent repetitions per level,
evaluating every run against the noiseless statevector distribution.

Fig.~\ref{fig:real_hw}(a) compares the fidelity measured at the
recommended shots with the simulated fidelity under snapshot noise. Across
the 40 circuits the hardware closely tracks the simulation (mean 0.9401
versus 0.9434, a gap of only $-0.0033$): budgets derived from historical
snapshots remain effective under live noise. (The absolute level is not comparable to
Table~\ref{tab:combined_comparison}, which covers the full test set.)

To test near-optimality, we measure the \textbf{per-run attainment}, the
fraction of individual runs whose Hellinger fidelity reaches
$\alpha \cdot F_{\mathrm{conv}}$. Unlike the per-circuit attainment rate
of Section~\ref{sec:exp_attain}, which is computed from the averaged
fidelity of each circuit, this captures single-execution reliability.
As shown in Fig.~\ref{fig:real_hw}(b),
the hardware attainment is 64\%, 85\%, and 87\% at $0.8N$, $1.0N$, and
$1.2N$, placing $N$ right at the elbow of the curve. Reducing the budget to
$0.8N$ barely changes the mean fidelity (0.9401 to 0.9280) but collapses
the attainment to 64\%, because fewer shots widen the per-run spread
($\propto 1/\sqrt{s}$) and push many runs below the target, while $1.2N$
lifts attainment only to 87\%. The recommended $N$ is thus close to the
smallest budget beyond which additional shots yield little further
reliability. The simulated sweep in Fig.~\ref{fig:real_hw}(b) has the same
elbow shape but sits above the device at every budget (96\% vs.\ 85\% at
$N$). This gap stems from the limited number of noise snapshots in the
database, so that some circuits run under conditions it has not yet
captured; it reflects database coverage rather than the recommendation
logic and should shrink as more snapshots are added.

\section{Conclusion}\label{sec:conclusion}

This paper replaces the conventional fixed-shot paradigm in noisy quantum
computing with circuit- and noise-aware shot recommendations. The
framework combines density-based
clustering for routing, a progressive-fidelity-guided regression path that
fits a confidence-bounded convergence model from only a few pilot
simulations, and a GNN fallback for out-of-distribution circuits. On the 271 of
327 test circuits (four families, six noise snapshots) served by the
regression path, it achieves a 93\% per-circuit success rate versus 80\%
under equal-budget uniform allocation; over all 327 circuits it reaches
the target fidelity with 23\% fewer shots than a uniform baseline; and on
a real IBM~Quantum device the recommended budgets transfer with a fidelity gap of only 0.0033 and sit at
the elbow of the per-run attainment curve. Future work includes building
the database directly from on-device executions, extending it to more
circuit families and larger qubit counts, applying the framework to
iterative algorithms with per-iteration budgets, and jointly optimizing
shots, fidelity, and execution time.

\bibliographystyle{IEEEtran}
\bibliography{ref}

\end{document}